# Signatures of superconductivity above 116 K in a pyramid nickelate under high pressure

Lingzhen Wang,[1,∥] Di Peng,[2,3,∥,*] Yunong Wang,[1,∥] Tao Luo,[2,∥] Yuxin Liu,[2,∥] Donghan Jia,[4] Jiyong Liu,[5] Feiyu Li,[1,6] Jiaxin Yan,[1] Jiaqi Chen,[1] Zhenfang Xing,[2] Na Du,[2] Fujun Lan,[2] Yilan Yu,[2] Fei Zhang,[7] Yuzhu Wang,[8] Hongbo Lou,[2] Zhidan Zeng,[2] Xinyu Wang,[4] Yehua Huang,[4] Joao Elias F. S. Rodrigues,[9] M. Mezouar,[9] Huiyang Gou,[4,*] Qiaoshi Zeng,[2,3,*] Xutang Tao,[1,*] and Junjie Zhang[1,*]

[1]State Key Laboratory of Crystal Materials, Institute of Crystal Materials, Shandong University, Jinan, Shandong 250100, China.

[2]Center for High Pressure Science and Technology Advanced Research, Shanghai 201203, China.

[3]Shanghai Key Laboratory of Material Frontiers Research in Extreme Environments (MFree), Shanghai Advanced Research in Physical Sciences (SHARPS), Shanghai 201203, China.

[4]Center for High Pressure Science and Technology Advanced Research, Beijing 100193, China.

[5]Department of Chemistry, Zhejiang University, Hangzhou, China

[6]College of Materials Science and Engineering, Qingdao University of Science & Technology, Qingdao 266042, China

[7]Institute of High Energy Physics, Chinese Academy of Sciences, Beijing 100049, China

[8]Shanghai Synchrotron Radiation Facility, Shanghai Advanced Research Institute, Chinese Academy of Sciences, Shanghai, China.

[9]European Synchrotron Radiation Facility, Grenoble 38000, France.

[∥]These authors contribute equally: L.W., D.P., Y. W., T.L., and Y.L.

*Email: junjie@sdu.edu.cn (J.Z.), txt@sdu.edu.cn (X.T.), zengqs@hpstar.ac.cn (Q.Z.), huiyang.gou@hpstar.ac.cn (H.G.) and di.peng@hpstar.ac.cn (D.P.)

**Layered nickelates have emerged as a family of high temperature superconductors following the discovery of superconductivity in thin films of infinite-layer nickelates with square-planar Ni coordination (T' structure) at a superconducting transition temperature ($T_c$) of 15 K[1] and subsequent in pressurized Ruddlesden-Popper nickelates with octahedral Ni coordination (T structure) near 80 K[2]. The highest $T_c$ has reached 74 K[3,4] and 96 K[5] in the T' and T structure, respectively. Here, we report signatures of superconductivity with an onset temperature exceeding 116 K under high pressure in a $La_4Ni_3O_{8-\delta}$ single crystal with a $T^*$ structure characterized by square-pyramidal Ni coordination. Comprehensive characterization including energy-dispersive spectroscopy, Raman Spectroscopy, and single-crystal X-ray diffraction evidenced high quality of the $La_4Ni_3O_{8-\delta}$ single crystals. In situ high-pressure synchrotron X-ray powder and single crystal diffraction measurements revealed a structural phase transition from T' to $T^*$ at ~21 GPa. High-$T_c$ superconductivity emerges above the phase transition pressure, with $T_c$ increasing upon further compression to 116.5 K at ~68 GPa. Notably, this is the highest $T_c$ to date among all known nickelate superconductors, interestingly with no indication of saturation over the pressure range investigated. These findings identify square-pyramidal Ni coordination as a new structural motif for high-temperature superconductivity in nickelates and suggest a promising route to further enhance $T_c$ of nickelates.**

A unified quantitative theory explaining the origin of high-temperature (high-$T_c$) unconventional superconductivity has remained elusive since the discovery of superconductivity in cuprates four decades ago[6,7]. Discovery of new high-$T_c$ superconductors is expected to provide new insights into unlocking the mystery. Recently, layered nickelates have emerged as the second family of unconventional superconductors with $T_c$ above the boiling point of liquid nitrogen[2,8,9], reaching 96 K in $(La,Sm)_3Ni_2O_7$ single crystals under high pressure[5]. Based on the local environments of nickel atoms, nickelate superconductors can be categorized as the following two types: (i) Square-planar nickelate superconductors with the T' structure. These materials mainly include thin films of infinite-layer $R_{1-x}A_xNiO_2$ (R=Nd, Pr, La and Sm; A=Sr, Ca, Eu)[1,10-15] and multi-layer $Nd_{n+1}Ni_nO_{2n+2}$ (n=4-8)[16,17]. The $T_c$ of infinite-layer nickelate thin films can be enhanced by applying pressure[3,4,18]. In particular, the $T_c$ of $Nd_{0.85}Sr_{0.15}NiO_2$[3] and $La_{0.8}Sr_{0.2}NiO_2$[4] freestanding membranes have been enhanced up to 74 K under high pressure. More recently, ambient-pressure superconductivity up to 18 K has been reported in single crystals of $La_6Ni_5O_{12}$[19] and $La_5Ni_4O_{10}$[20], which was synthesized via topotactic reduction from their parent compounds that were grown under a pressure of 5-7 GPa. (ii) Octahedral nickelate superconductors with the T structure. To date, high pressure is required to induce superconductivity in bulk nickelate materials. Superconductivity has been reported in pressurized single crystals of $(La,R)_3Ni_2O_7$ (R=Pr, Nd, Sm)[2,5,21,22], $R_4Ni_3O_{10}$ (R=La and Pr)[23-27], $La_2NiO_4·La_3Ni_2O_7$[28,29], and $La_2NiO_4·La_4Ni_3O_{10}$[30-33]. By mimicking the crystal structure in the superconducting state using compressive strain, thin films of $(La,Pr,Sm)_3Ni_2O_7$[34-36], $La_2NiO_4·La_3Ni_2O_7$[37] and $La_3Ni_2O_7·La_4Ni_3O_{10}$[37] have been successfully grown and they show high-$T_c$ superconductivity at ambient pressure. However, the highest $T_c$ at ambient pressure is 63 K in bilayer nickelate thin films[36], which is much lower than that in single crystals under high pressure[5].

Discovering a new structure type that can host high-$T_c$ superconductivity in nickelates beyond T' and T is intriguing but remains very challenging. Besides T' and T structure, the $T^*$-structure cuprates, which consist of pyramid environment of Cu, also could support high-$T_c$ superconductivity[38]. More importantly, the trilayer cuprate containing $T^*$ structure hosts the highest $T_c$ among all unconventional superconductors, which is 134 K[39] at ambient pressure and 164 K[40] under high pressure. $La_4Ni_3O_8$, a $T^*$-structure nickelate consisting of $NiO_5$ pyramids with five-coordinate Ni atoms separated by fluorite-type layers, has been reported by Cheng et al.[41] at pressures higher than 21.6 GPa based on Rietveld refinements on synchrotron X-ray powder diffraction data. However, no superconductivity or even metallicity has been reported in $T^*$- $La_4Ni_3O_8$[41]; instead, robust insulating behavior maintains in pressurized $La_4Ni_3O_8$ polycrystalline powders up to 50 GPa[41]. For nickelates, previous reports have clearly shown that high-quality single crystals and hydrostatic pressure environment are crucial for inducing superconductivity at high pressures[5,8,9,29]. With these motivations, we focused on synthesis of high-quality $La_4Ni_3O_8$ single crystals and investigation of their structures and transport properties under high pressures using helium as the hydrostatic pressure transmitting medium (PTM).

## Results and Discussion

### Single crystal growth and topotactic reduction

Like other low-valence square-planar nickelates, $La_4Ni_3O_8$ cannot be directly synthesized[42]; it can only be obtained via topotactic reduction of $La_4Ni_3O_{10-\delta}$[42,43]. **Figure 1a** shows the structural transition from the trilayer Ruddlesden-Popper phase to the square-planar trilayer $La_4Ni_3O_8$. In the topotactic reduction, all the inner apical oxygen atoms of the trilayer $NiO_6$ are removed, while the outer apical oxygen atoms migrate and rearrange, leading to the transformation of the rock-salt LaO layers into fluorite-type $La_2O_2$ blocks[44]. Here, $La_4Ni_3O_{10}$ single crystals in a plate morphology were grown using the ambient-pressure flux method[45]. **Extended Data Figure 1** shows the scanning electron microscopy (SEM), energy dispersive spectroscopy (EDS), Raman spectroscopy, X-ray diffraction, and temperature-dependent resistance of $La_4Ni_3O_{10}$ single crystals, revealing that the thin-plate single crystals exhibit excellent composition homogeneity and high crystal quality.

To obtain high-quality $La_4Ni_3O_8$ single crystals, we built a high-vacuum topotactic reduction setup[46] (**Figure 1b**), which can provide reaction environments of “high vacuum + reducing agent $LiAlH_4$”. Compared with reduction using gas (e.g., 4% $H_2/N_2$)[43], our setup shortens the topotactic reduction time from 5 days to 25 h, substantially improving the efficiency of sample preparation. **Figure 1c** presents the X-ray powder diffraction pattern collected on pulverized single crystals of the reduction product from $La_4Ni_3O_{10-\delta}$. All peaks match well with that of $La_4Ni_3O_8$. Rietveld refinement using the structural model of $La_4Ni_3O_8$ converged to $R_{wp} = 4.47\%$, $R_p = 3.37\%$ and GOF = 1.56. The obtained lattice parameters are $a$ = 3.9687(6) Å and $c$ = 26.1061(5) Å, which are consistent with previous reports[43]. Moreover, we performed single-crystal orientation on the obtained $La_4Ni_3O_8$ (**Figure 1d**) and found that the crystal surface exhibits perfect in-plane $(00l)$ orientation. These results demonstrate that ambient-pressure flux growth coupled with high-vacuum topotactic reduction can prepare $La_4Ni_3O_8$ single crystals with preferred in-plane orientation.

## Crystal quality

**Figures 2a,b** show the SEM images of two typical $La_4Ni_3O_8$ single crystals. Minor microcracks are observed on the crystal surface, originating from structural change during the reduction process. To characterize the uniformity of the single crystals, EDS and Raman spectroscopy were performed at various positions on multiple samples. **Figure 2c** shows the ratio of La:Ni for two single crystals. The values of La:Ni at various positions are close to 4/3, evidencing excellent composition homogeneity across the whole single crystals. **Figure 2d** shows the Raman spectra of five single crystals, all of which show identical peaks at the same positions, demonstrating high homogeneity. In order to further characterize the quality of as-prepared single crystals, X-ray single crystal diffraction was carried out. **Figures 2e,f** present the $(hk0)$ and $(h0l)$ planes reconstructed from X-ray diffraction data (2255 frames in total) on a $La_4Ni_3O_8$ single crystal with dimensions of $0.114 \times 0.097 \times 0.097$ $mm^3$ at 296(2) K. The peaks are sharp and bright, and obey the selection rule of $I4/mmm$, demonstrating high crystal quality. **Figure 2g** presents temperature dependence of resistance on a typical $La_4Ni_3O_8$ single crystal. A clear metal-insulator transition is observed at 105 K, which corresponds to the formation of charge and spin stripes[43,47]. Notably, metallicity above the 105 K transition is observed for the first time[41,43], further corroborating the high quality of as-prepared single crystals. Moreover, signatures of the formation of charge and spin stripes are evident in magnetic susceptibility and heat capacity (**Extended Data Figure 2**), consistent with previous reports[43,47].

## Superconductivity above 116 K under high pressure

**Figures 3a,b** display the temperature-dependent resistance of Crystal #6 over the pressure range of 6-68.2 GPa using helium as PTM. The charge and spin stripe state at 105 K at ambient pressure[43,47] has already been suppressed at 6 GPa. Upon further compression, the material become more and more metallic. Two apparent drops in resistance, one at ~20 and the other at ~70 K, are observed at 28.8 GPa. Similar two-step superconducting transitions have been reported in thin-film nickelates[37,48]. With the increase of pressure, the 70 K transition shifts systematically toward higher temperatures without saturation up to 68.2 GPa, while the other anomaly remains at almost a constant temperature (~20 K). The inset of **Figure 3b** shows the establishment of a zero-resistance superconducting state with a $T_c^{zero}$ of 3.1 K. **Figure 3c** presents the temperature dependent resistance of Crystal #6 at 68.2 GPa at zero magnetic

fields. The transition onset temperature reaches 116.5 K, as clearly shown in the inset. We further performed field-dependent resistance measurements at 68.2 GPa. The 116.5 K transition was progressively suppressed by the applied magnetic field, suggesting the superconducting nature of the resistance drop. **Figures 3d,e** show the resistance curves of Crystal #7, where the superconducting transition gradually emerges and moves to higher temperatures with pressure, reaching $T_c^{onset}$ of 110 K at 71 GPa. **Extended Data Figure 4** shows the temperature dependence of resistance at various pressures for different crystals; clear suppression is observed, consistent with a superconducting transition. We also tuned topotactic reduction conditions, in particular, reaction time to optimize the oxygen content. **Extended Data Figures 3** show the transport properties of two crystals using reaction time of 15 h and 30 h, respectively, where superconducting transitions are observed in the 15 h-reduction crystal under high pressure but absent in the 30 h-reaction crystal. The semiconducting behavior in the normal state of 15 h reaction and absence of superconducting transition in 30 h-reduction sample demonstrate that reduction time of 15 h is not enough but 30 h is already over-reduced, thus we utilized 25 h as an optimized condition to prepare $La_4Ni_3O_8$ single crystals.

## Crystal structure under high pressure at room temperature

To clarify the pressure-induced structural change, we followed the evolution of the synchrotron X-ray diffraction patterns of pulverized $La_4Ni_3O_8$ single crystals at room temperature with pressures up to 51.9 GPa (**Figure 4a**, Run #2) and 76.5 GPa (**Extended Data Figure 5a**, Run #1). Shoulder peaks emerge in the diffraction profiles around the T' (110) and (200) reflections at ~21.6 GPa (**Figures 4b,c**), signaling the onset of a structural transition, and analogous changes are observed in the corresponding profiles of Run 1 (**Extended Data Figures 5b,c**). The existence of three diffraction peaks at $Q \sim 2.3$ $Å^{-1}$ indicates coexistence of two phases, suggesting a first-order phase transition. **Figures 4d,e** show the pressure-dependent lattice parameters extracted from LeBail fit. The lattice contracts within the *ab* plane and expands along the *c* axis, giving an overall reduction in unit-cell volume. This lattice response is qualitatively consistent with the T'-$T^*$ transformation reported by Cheng et al.[41]

To determine the crystal structure at high pressures, in-situ synchrotron single-crystal X-ray diffraction (SC-XRD) measurements were also carried out up to 41.2 GPa at room temperature. At 1.4 GPa, $La_4Ni_3O_8$ crystallizes in the body-centered tetragonal structure with space group $I4/mmm$ (No. 139), consistent with the results at ambient pressure. At 22.8 GPa, we observe a pronounced change in the relative intensities of the Bragg reflections such as (206) and (204), evidencing a structural phase transition. **Figure 4f** shows the structural model obtained at 40 GPa, which consisting of a square-planar infinite layer in the middle and two outer layers of pyramids. Compared with the low-pressure T' structure, the fluorite-like La-$O_2$-La blocks are reconstructed into rock-salt-like LaO–LaO blocks, with oxygen from the fluorite blocks occupying the apical sites of the outer Ni atoms in the trilayer. **Figure 4g** presents the local environments of Ni atoms with bond length and angles labeled. To further verify the crystal structure, we performed Rietveld refinement on the synchrotron X-ray diffraction pattern collected at 40.5 GPa using the structural model obtained from SC-XRD (**Figure 4h**). The refinement converged to $R_{wp} = 5.96\%$ and GOF = 1.99, corroborating the $T^*$ structure under high pressure.

## Phase diagram

**Figure 5** presents the phase diagram of $La_4Ni_3O_8$ as a function of temperature and pressure by summarizing the transport and structural data from multiple independent measurements on different samples. This phase diagram consists of three electronic phases: a charge/spin stripe phase, a normal metal and a superconductor. As shown in the phase diagram, hydrostatic pressure suppresses the charge-stripe phase of $La_4Ni_3O_8$ and drives the system into a metallic state below 3 GPa. At room temperature, a structural transition from the T′ phase to the $T^*$ phase occurs at ~21.6 GPa. A superconducting transition is observed at 28.8 GPa, and the $T_c$ increases with the increase of pressure, reaching 116.5 K at a pressure of 68.2 GPa. Interesting, the $T_c$ has not saturated up to our highest pressure studied in this work.

## Conclusion

We report signatures of superconductivity in a new nickelate with $T^*$ structure under high pressure, which exhibits $T_c^{onset}$ of 116.5 K at 68.2 GPa, the highest reported to date among all reported nickelate superconductors. Remarkably, the superconducting transition temperature continues to increase with pressure, showing no sign of saturation even at the highest pressure investigated. Our findings expand the family of nickelate high temperature superconductors and highlight square-pyramidal Ni coordination as a promising structural motif for achieving even higher transition temperatures in nickelate superconductors.

## Methods.

**Single crystal growth of $La_4Ni_3O_{10-\delta}$.** $La_2O_3$ (Sigma-Aldrich, 99.99%) and NiO (Alfa Aesar, 99.99%) were baked at 1000 °C for 24 h prior to use. $La_2O_3$ and NiO were weighed (molar ratio La:Ni= 2:3), mixed with flux NaCl-KCl[49] (mass ratio $La_4Ni_3O_{10}$: NaCl: KCl=1: 14: 16) and ground in an agate mortar. Then the mixture was loaded into an $Al_2O_3$ crucible and placed into muffle furnace. The mixture was heated from room temperature to 1025 °C in 6 h, held at 1025 °C for 24h, and then cooled to 945 °C for 192 h. After crystal growth, the flux was removed by rinsing with deionized water, and plate $La_4Ni_3O_{10-\delta}$ single crystals were obtained by sieving.

**Topotactic reduction.** Topotactic reduction was performed in a custom-built reduction apparatus using a solid reducing agent ($LiAlH_4$) and a physical separation strategy. This process relies mainly on the decomposition of solid hydride to release pure hydrogen gas under vacuum, which then participates in the reduction reaction. Specifically, 0.1 g of $La_4Ni_3O_{10-\delta}$ crystals and 0.25 g of $LiAlH_4$ (Energy Chemical, 97%) were loaded into an $Al_2O_3$ crucible and physically separated using aluminum foil. The crucible was placed in the apparatus, and the system was evacuated to $10^{-5}$ Pa at room temperature. The temperature was then increased from room temperature to 280 °C at 1.4 °C/min, held for 10-30 h, and decreased to room temperature at 1.4 °C/min. After reduction, $La_4Ni_3O_8$ crystals were obtained. No post-treatment (e.g., washing, separation, or drying) of the reduction product was required because the precursor was not in direct contact with the solid reducing agent.

**Powder X-ray diffraction.** A Bruker AXS D2 Phaser X-ray powder diffractometer was used to check the phase purity. Data were collected at room temperature using Cu $K_\alpha$ radiation ($\lambda$ = 1.5418 Å) in the $2\theta$ range of 10 - 90° with a scan step size of 0.01° and a scan time of 0.48 s per step. TOPAS 6 was used for Rietveld refinement. Refined parameters include the background (Chebyshev function, order 5), sample displacement, lattice parameters, grain size, and strain.

**Single-crystal X-ray diffraction.** Single-crystal X-ray diffraction data were collected on a Brucker AXS D8 Venture (Mo-Kα radiation, $\lambda = 0.71073$) diffractometer at 296 K. A single crystal with dimensions of $0.114 \times 0.097 \times 0.097$ $mm^3$ was used for this experiment. Indexing was performed using Bruker APEX5[50] software. Data integration and cell refinement were performed using SAINT, and multi-scan absorption corrections were applied using the SADABS program. The structure was solved by direct methods and refined with full matrix least-squares methods on $F^2$. All atoms were modelled using anisotropic displacement parameters, and the refinements converged for $I > 2\sigma(I)$, where I is the intensity of reflections and $\sigma(I)$ is the standard deviation. Calculations were performed using SHELXTL[51] and Olex2[52].

**Scanning Electron Microscopy.** The morphology of the as-prepared crystals was examined by using a scanning electron microscope. The SEM images were obtained by a Gemini SEM-500 microscope with incident electrons of 12 kV.

**Energy Dispersive Spectroscopy.** The X-ray spectrometer OXFORD ultim max was used for the qualitative and quantitative analyses of the as-prepared crystals. To ensure the crystals can be recovered after measurement, the crystals were placed on a silicon wafer, ethanol was dropped onto the wafer, and the sample was dried prior to testing.

**Raman Spectroscopy.** The Raman spectra were acquired using a LabRAM Odyssey Raman microscope (Horiba Ltd.) equipped with a 532 nm laser as the excitation source. The silicon wafer carrying the crystals was placed under the Raman microscope, and the measurement was performed after focusing on the target phase. The laser intensity was set to 10% for the measurement.

**In-situ High-Pressure resistance measurements.** All single crystals were checked with Raman spectroscopy prior to high-pressure transport measurements. High-pressure electrical transport measurements were performed on $La_4Ni_3O_8$ single crystals annealed for 15, 20, 23, 25, 27 and 30 h, respectively, using BeCu diamond anvil cells (DACs) with diamond culets of different sizes (200 μm, 200-180 μm bevelled and 240-200 μm bevelled). For most experiments, samples were loaded into pre-indented gasket holes with helium as PTM. For comparison, non-hydrostatic compression experiments (without PTM) were also conducted to clarify the role of hydrostaticity on the $La_4Ni_3O_8$ samples annealed for 25 h. Four gold leads were manually positioned on the sample surface, and electrical contacts were achieved by mechanical contact established inside DAC sample chambers. Resistance was measured under high pressure using the standard four-probe method. Tiny ruby balls placed adjacent to the sample inside the DAC sample chamber were used for pressure calibration, with pressures determined by tracking the room-temperature position of the ruby fluorescence R1 peak. All transport measurements were carried out on a Quantum Design Physical Property Measurement System (PPMS) over a temperature range of 2-300 K, with magnetic fields up to 7 T.

**In-Situ high-pressure powder X-ray diffraction measurements.** In situ high-pressure synchrotron powder X-ray diffraction (XRD) measurements were performed at room temperature at the beamline BL17UM, SSRF, China (Run 1) and ID31, HEPS, China (Run 2), with X-ray wavelengths of 0.6209 Å (Run 1) and 0.2952 Å (Run 2). Powder samples, which were prepared by pulverizing single crystals, were loaded into DACs with culet diameters of 180 μm (Run 1) and 100 μm (Run 2). Helium served as the PTM and Au as the pressure calibrant in both runs, and the pressure was controlled using a gas-membrane system. Two-dimensional diffraction images were collected with DECTRIS EIGER2 XE CdTe 16M area detectors and azimuthally integrated into one-dimensional diffraction profiles using Dioptas[53]. Le Bail profile fitting and Rietveld refinement were performed using GSAS-II[54].

**In-Situ high-pressure single crystal X-ray diffraction measurements.** To unravel the pressure-induced structural evolution of $La_4Ni_3O_8$, we conducted a series of synchrotron-based single-crystal X-ray diffraction experiments at room temperature. Two high-quality single-crystal fragments of $La_4Ni_3O_8$, approximately 20 µm in diameter, were loaded into a DAC equipped with 300 µm culet anvils. A rhenium gasket was pre-indented to a thickness of 30 µm and a 150 µm diameter hole was drilled to serve as the sample chamber; inside, the two crystals were placed together with a ruby ball and a small gold chip for precise pressure calibration. Helium gas was loaded as the PTM at high pressure to maintain the best hydrostatic conditions over the entire investigated pressure range. The high-pressure single-crystal diffraction measurements were carried out at the beamline ID27, European Synchrotron Radiation Facility (ESRF), France, using a monochromatic X-ray beam of wavelength 0.2229 Å focused to a diameter of approximately 1 µm. At each pressure step, diffraction data were collected by ω-scanning in steps of 0.5° while the DAC was rotated from -32° to +32° about the vertical axis, a strategy that maximizes the accessible reciprocal-space coverage. Pressure was determined from the shift of the ruby R1 fluorescence line, crosschecked against the equation of state of gold by diffraction, yielding an uncertainty of less than 0.2 GPa over the entire pressure range. The raw data were processed with the $\text{CrysAlis}^{\text{Pro}}$ software package, including peak hunting, unit-cell indexing, and intensity integration; all structures were solved by intrinsic phasing with SHELXT[55] and subsequently refined against $F^2$ using SHELXL[55]. The refinements remained robust throughout the pressure series, with final $R_1$ values typically below 4 %, confirming the excellent quality of the data and the validity of the structural models for all stable phases.

**Data availability.** The data supporting the findings of this study are available from the corresponding authors upon request.

**Acknowledgements.** J.Z. is grateful to Prof. Guang-Ming Zhang for helpful discussions. Work at Shandong University was supported by the Natural Science Foundation of Shandong Province, China (Grant No. ZR2026ZD32) and the National Natural Science Foundation of China (Grants Nos. 12374457). Q.Z. and D.P. acknowledge the support of National Natural Science Foundation of China (Grants Nos. T2625019 and 12674169) and the Shanghai Key Laboratory of Material Frontiers Research in Extreme Environments, China (grant no. 22dz2260800). H.G. acknowledges funding support from the National Science Fund for Distinguished Young Scholars (Grant number T2225027). We thank the team of beamline 17UM (https://cstr.cn/31124.02.SSRF.BL17UM) at the Shanghai Synchrotron Radiation Facility and beamline BLID31 (https://cstr.cn/31138.02.HEPS.ID31) of the High Energy Photon Source for assistance with the in-situ high-pressure X-ray diffraction measurements at room temperature. We thank the European Synchrotron Radiation Facility (ESRF) for providing in-house beamtime at the ID27 beamline and for the assistance of the beamline scientists during the single-crystal X-ray diffraction measurements.

**Author contributions.** J.Z. and X.T. conceived the research project. J.Z. and D.P. coordinated the experiments. L.W. prepared single crystals, performed X-ray powder diffraction experiments, and carried out the SEM, EDS, Raman spectroscopy, magnetic susceptibility and transport measurements at ambient pressure with the help of J.Z., Y.W., J.Y., and J.C. Y.W. built the home-made topotactic reduction setup with the guidance of J.Z. Y.W. carried out topotactic reduction with the help of J.Z and D.P. D.P., T.L., Z.X., Y.Y. and N.D. measured the resistivity using helium as the PTM under pressure with the help of Q.Z. D.P., Y.L., F.L., Y.Y., F.Z., H.L., Y.W., Z.Z. and Q.Z. performed the synchrotron PXRD measurements and data analysis under high-pressure using helium as the PTM. J.L. carried out single-crystal X-ray diffraction measurements at room temperature and ambient pressure. D.J., X.W., Y.H., J.E.F.S.R., M.M., and H.G. performed high-pressure synchrotron X-ray single crystal diffraction at room temperature. All authors discussed and analyzed the data. L.W., J.Z., D.P. and Q.Z. wrote the draft with contributions from all authors. L.W., D.P., Y. W., T.L., and Y.L. contribute equally.

**Competing interests.** The authors declare no competing interests.

**Correspondence and requests for materials** should be addressed to Junjie Zhang, Xutang Tao, Qiaoshi Zeng, Di Peng or Huiyang Gou.

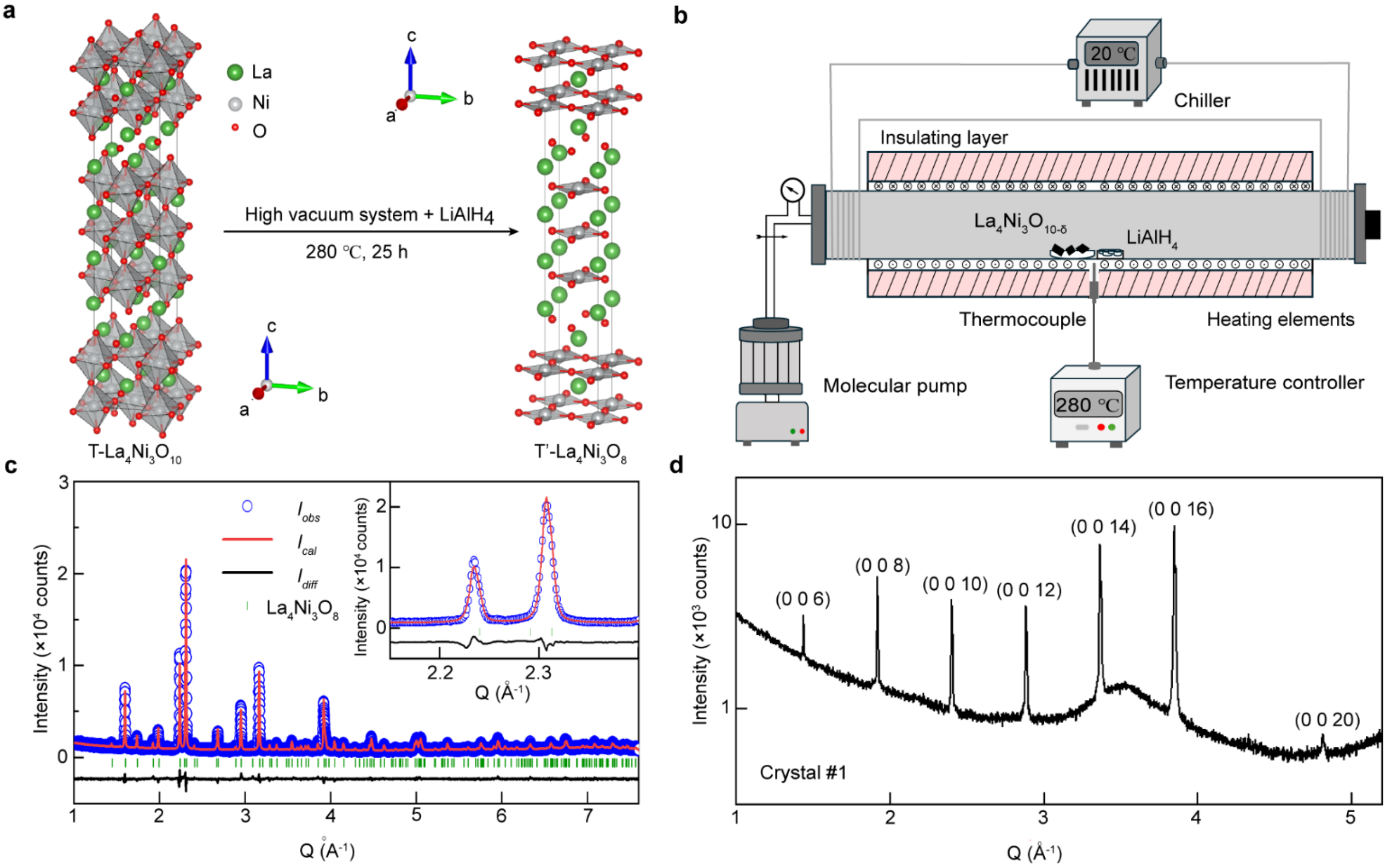

**Fig. 1 | Synthesis of $La_4Ni_3O_8$ using a home-made topotactic reduction setup through deintercalation of Ruddlesden-Popper $La_4Ni_3O_{10-δ}$.** **a**, Structural change from $La_4Ni_3O_{10}$ to $La_4Ni_3O_8$. **b**, Schematic of home-made topotactic reduction setup**.** **c,** Rietveld refinements of powder X-ray diffraction data of pulverized single crystals of $La_4Ni_3O_8$. **d**, X-ray diffraction pattern of a (00$l$)-oriented $La_4Ni_3O_8$ single crystal (Crystal #1).

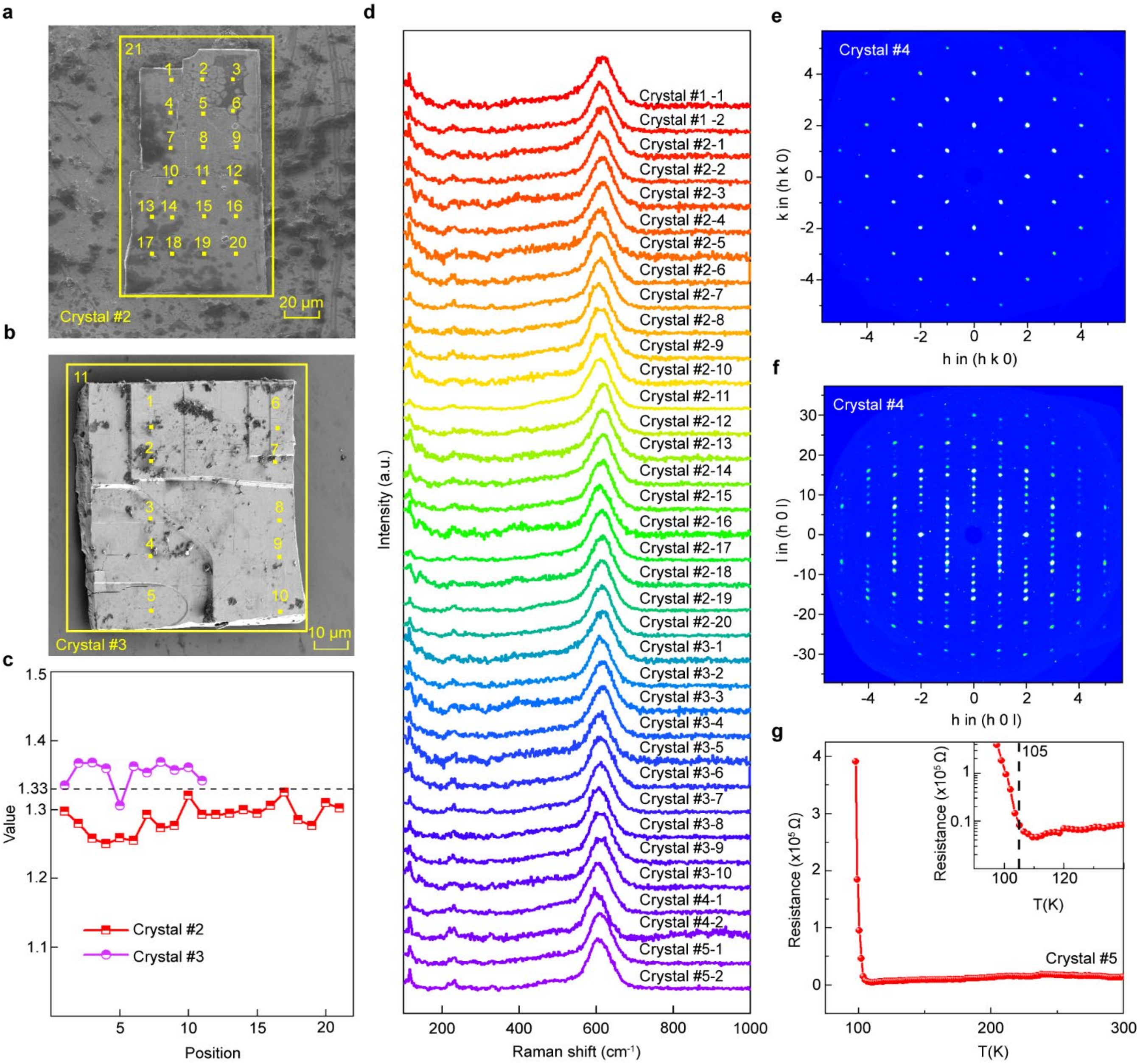

**Fig. 2 | Characterization of $La_4Ni_3O_8$ single crystals using various techniques.** **a, b**, Typical SEM images of $La_4Ni_3O_8$ single crystals (Crystal #2 and #3). The numbers labeled in yellow indicating the positions at which EDS and Raman spectra were collected. **c**, EDS mapping of $La_4Ni_3O_8$ single crystals (Crystal #2 and #3). **d**, Raman Spectra of $La_4Ni_3O_8$ single crystals (Crystal #1-5). **e, f**, Reconstructed ($hk0$) and ($h0l$) planes from single-crystal X-ray diffraction data collected at room temperature. **g**, Temperature-dependent resistance of a typical in-plane ($00l$) oriented $La_4Ni_3O_8$ single crystal (Crystal #5).

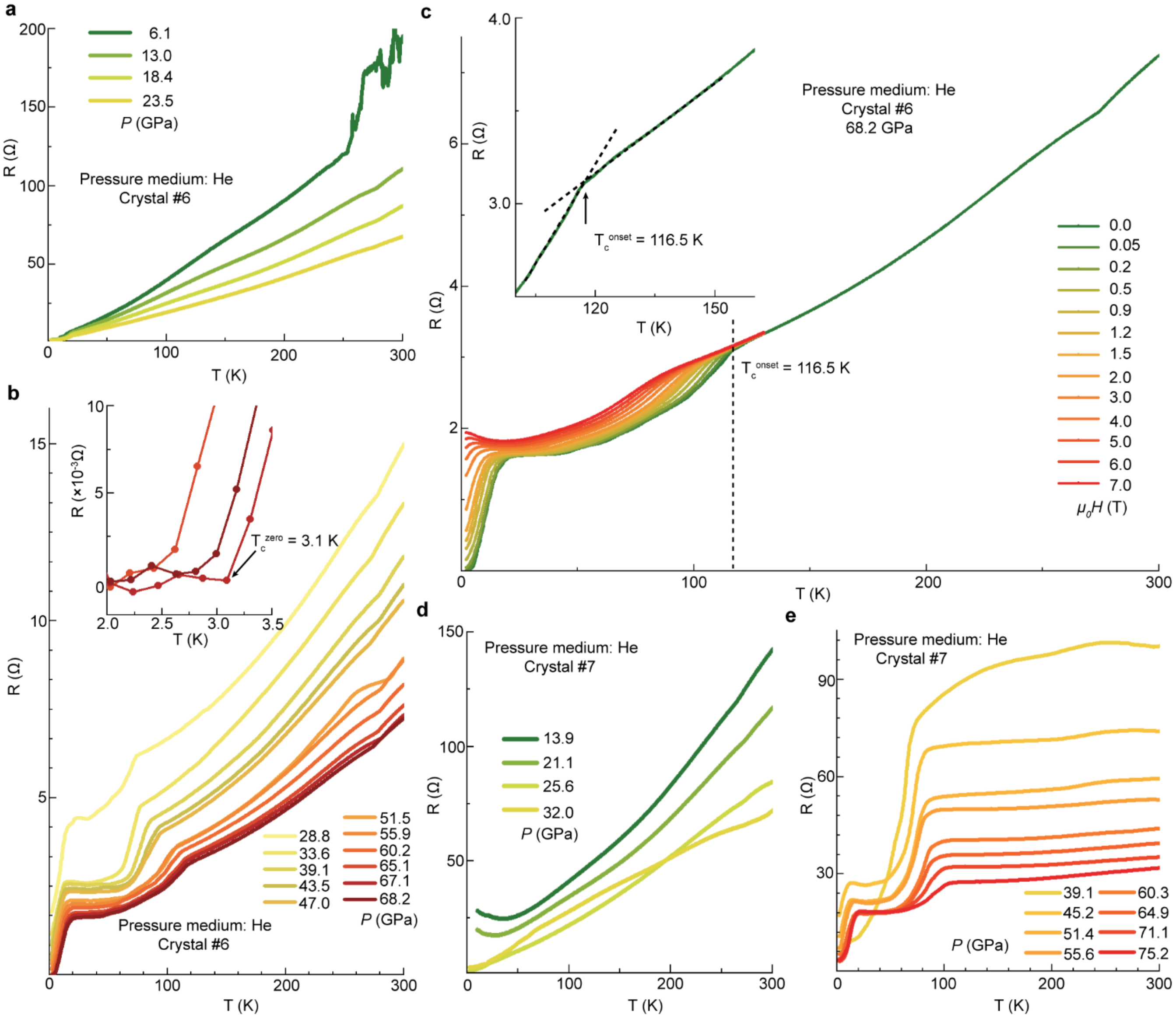

**Fig. 3 | High-temperature superconductivity in $La_4Ni_3O_8$ single crystals under high pressure.** **a,b**, Temperature-dependent resistance of Crystal #6 under pressures from 6 to 68.2 GPa in a helium-filled DAC. The inset shows zero resistance. **c**, Effect of magnetic field on the resistance of Crystal #6 at 67.1 GPa. The upper left inset illustrates the superconducting transition at 116.5 K. **d-e**, Temperature-dependent resistance of Crystal #7 from 14 up to 75 GPa using helium as pressure transmitting medium.

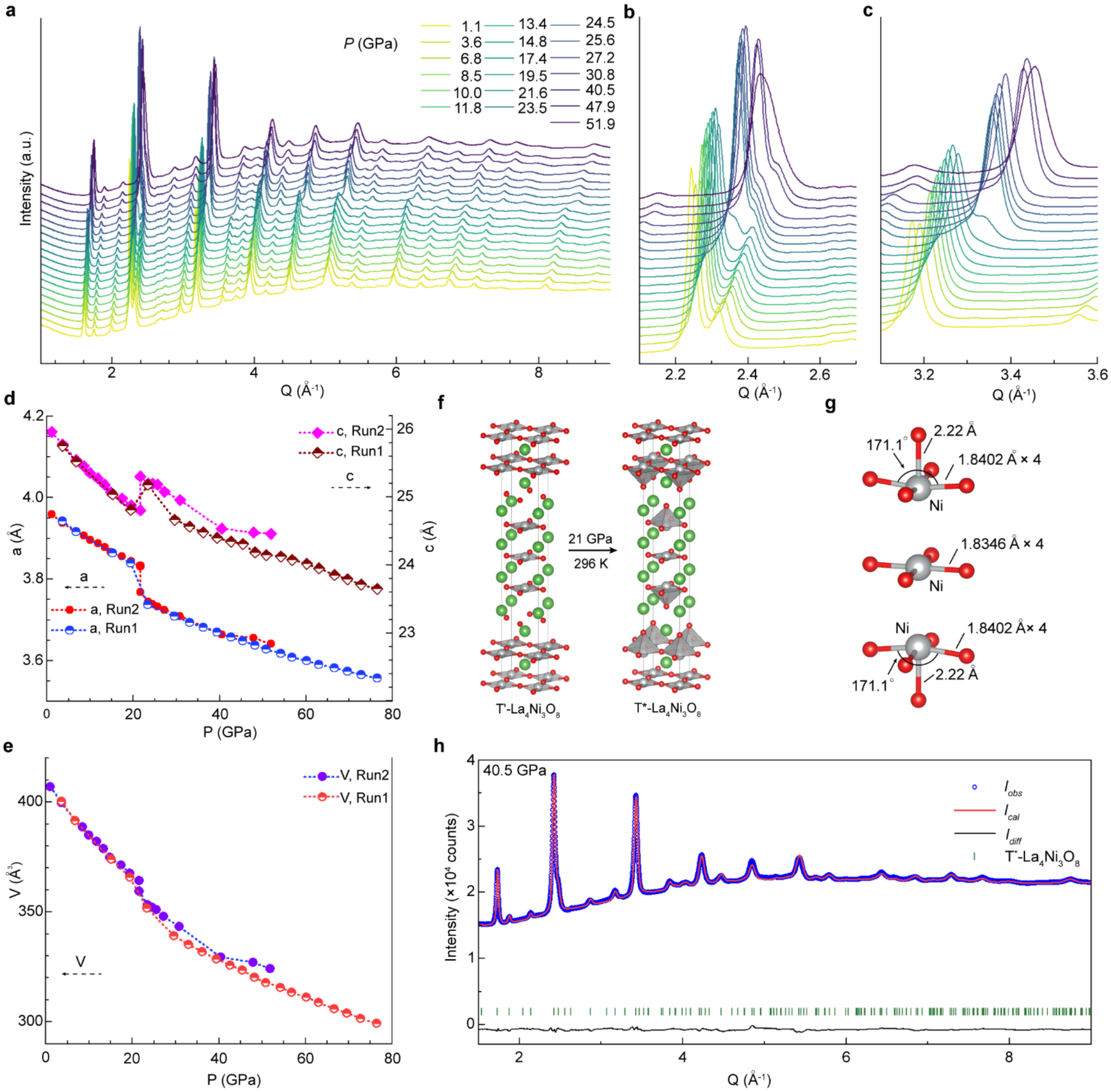

**Fig. 4 | Room-temperature crystal structure of $La_4Ni_3O_8$ under high pressure. a,** Synchrotron X-ray powder diffraction patterns collected at room temperature with pressure up to 51.9 GPa. **b,c,** Enlarged views of peak merging around $Q$ ~2.3 and 3.3 Å$^{-1}$, indicating a structural transition at ~21.6 GPa. **d,e,** Lattice parameters extracted from LeBail fitting as a function of pressure. **f**, Structural model obtained at 40 GPa using single-crystal diffraction. **g**, Local environment of Ni at 40 GPa. **h**, Rietveld refinement on synchrotron X-ray powder diffraction data collected at 40.5 GPa using the single-crystal structural model.

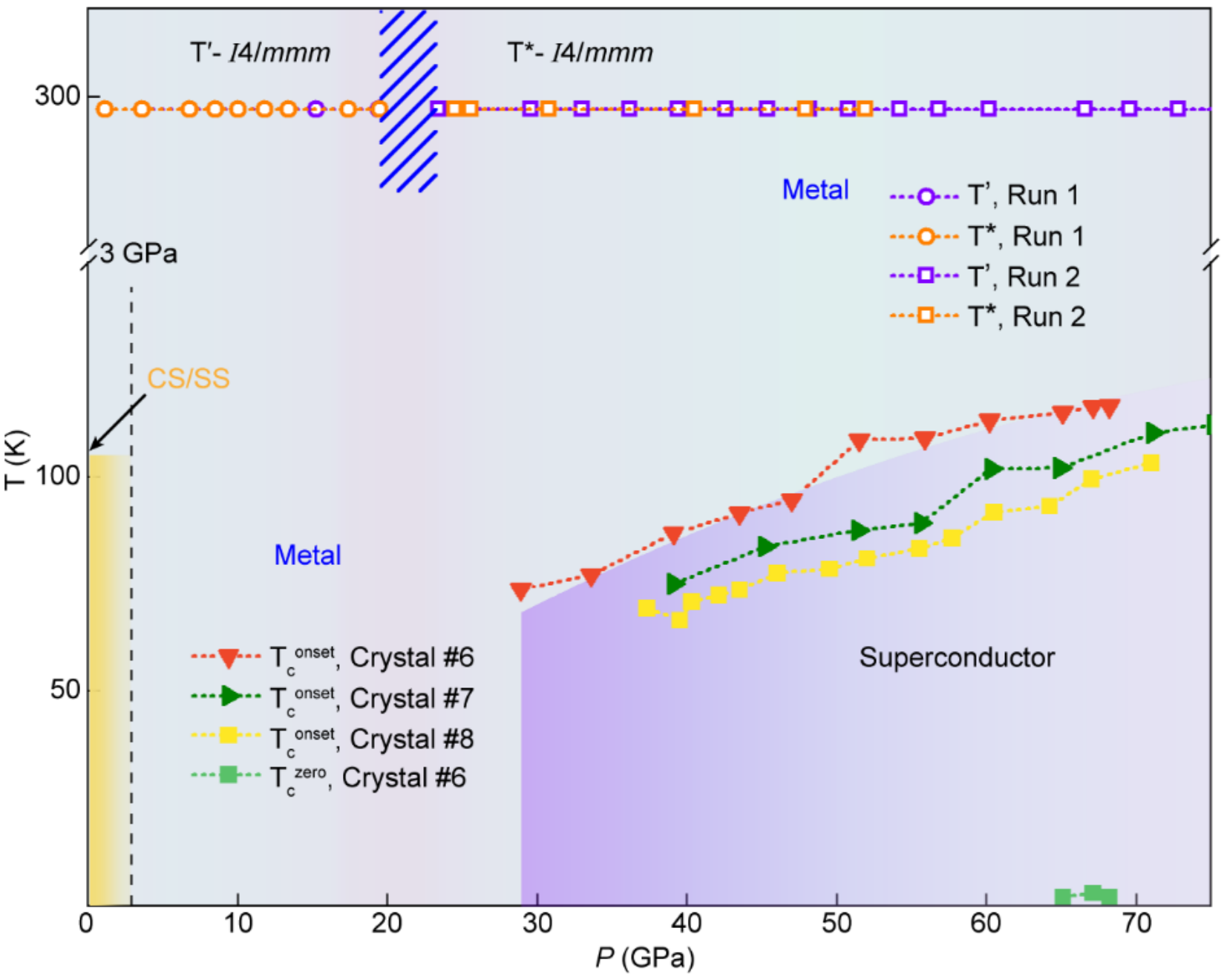

**Fig. 5** | Phase diagram of $La_4Ni_3O_8$. CS indicates charge stripe and SS is short for spin stripe.

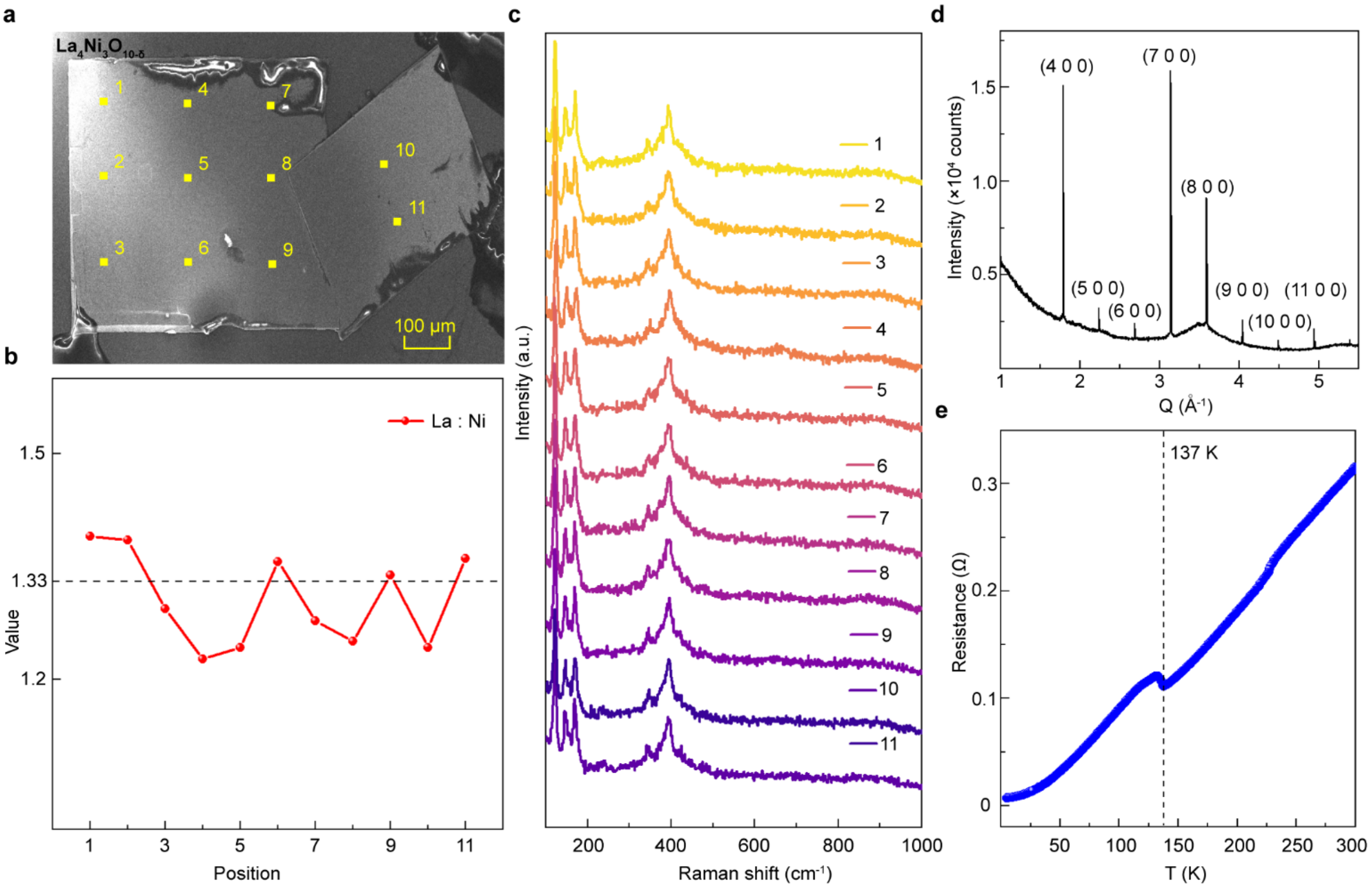

**Extended Data Fig. 1 | Characterization of $La_4Ni_3O_{10-δ}$ single crystals grown via ambient-pressure flux method. a**, SEM image of a $La_4Ni_3O_{10-δ}$ single crystal grown at ambient pressure. The numbers of 1-11 labeled in yellow indicating the positions at which EDS and Raman spectra were collected. **b, c**, EDS mapping and Raman spectra data corresponding to **a**. **d**, X-ray diffraction pattern of a typical $La_4Ni_3O_{10-δ}$ crystal. **e**, Resistance of a typical $La_4Ni_3O_{10-δ}$ single crystal.

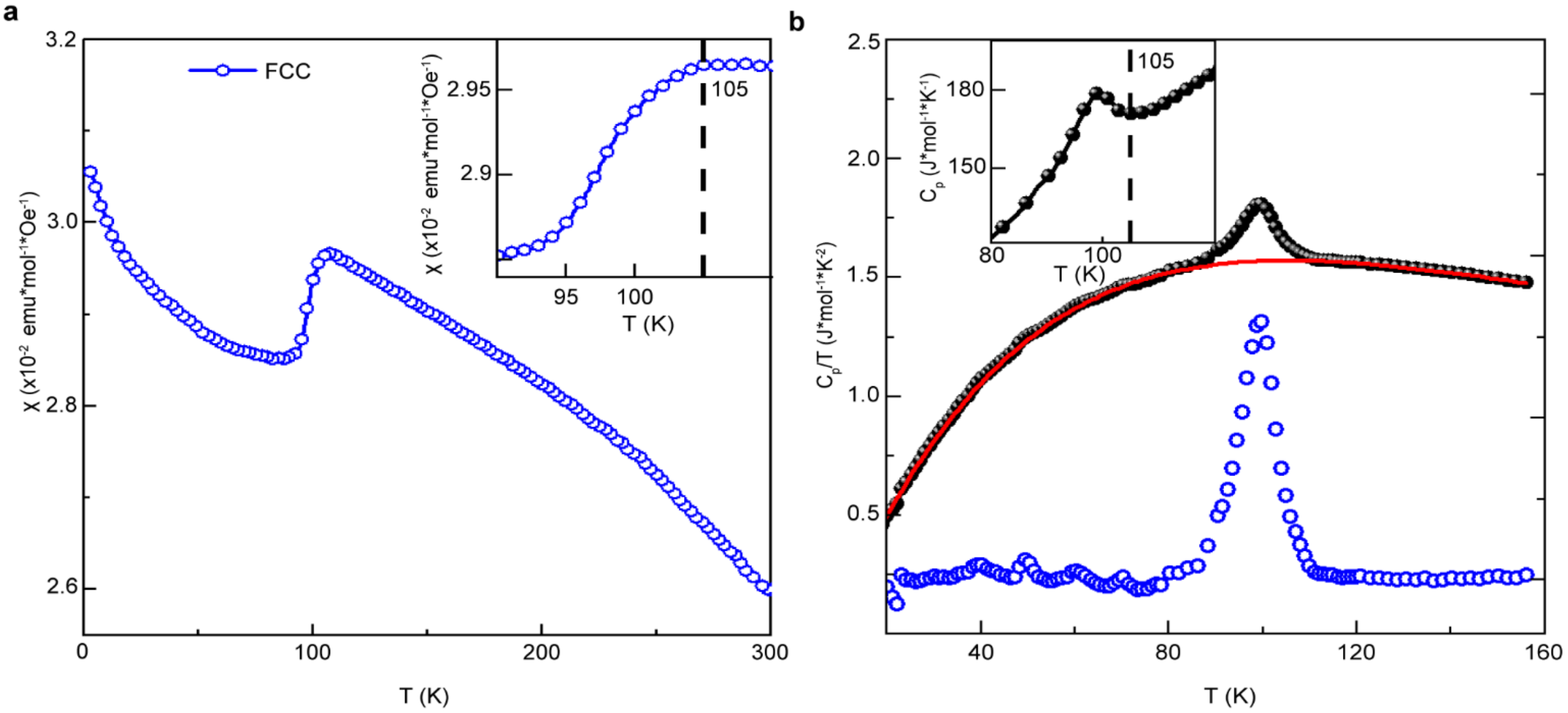

**Extended Data Fig. 2 | Physical properties of $La_4Ni_3O_8$ at ambient pressure. a**, Magnetic susceptibility of pulverized $La_4Ni_3O_8$ single crystals under a magnetic field of 5 T. **b,** Heat capacity of pulverized $La_4Ni_3O_8$ single crystals.

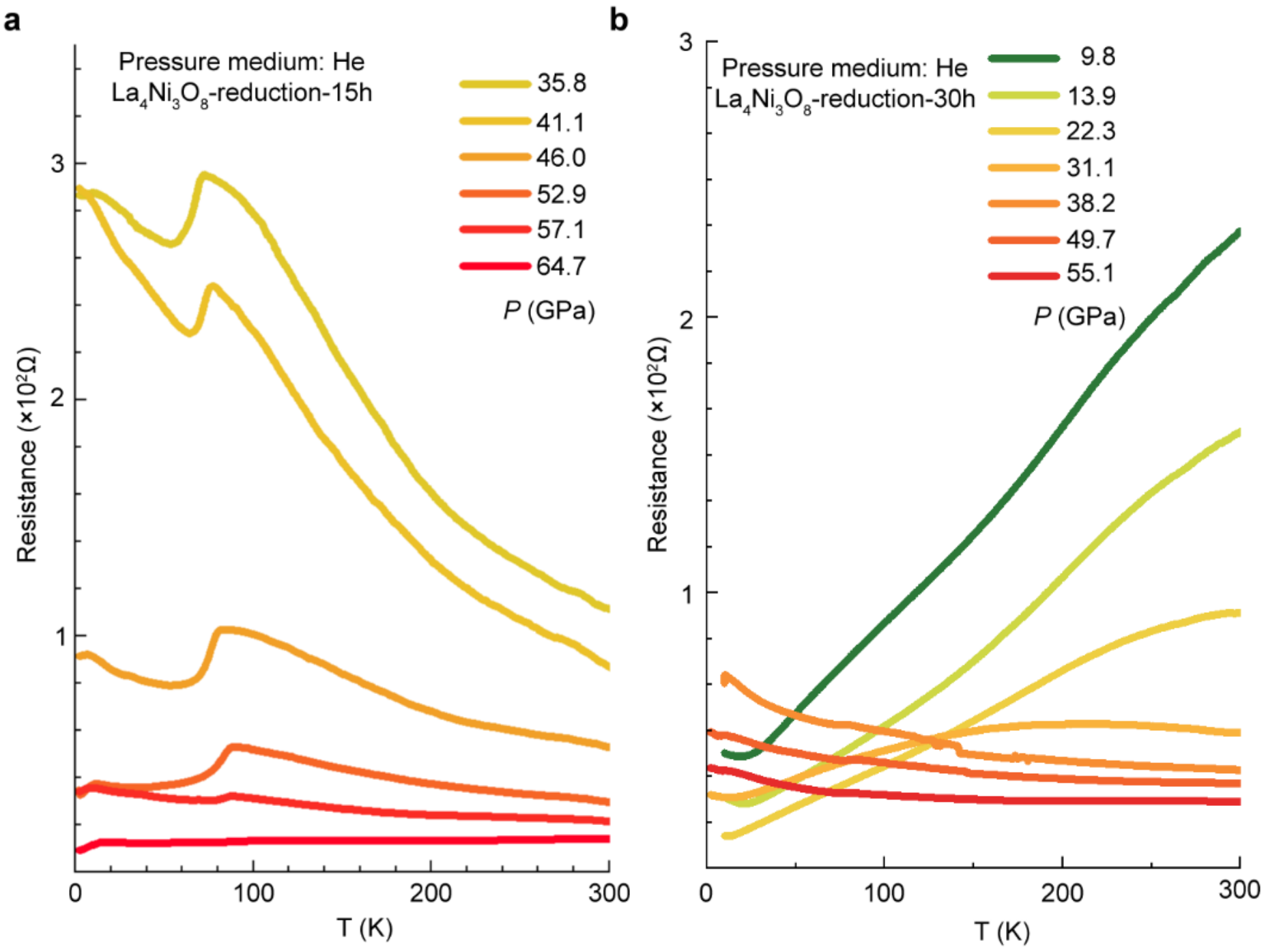

**Extended Data Fig. 3 | Temperature-dependent resistance of $La_4Ni_3O_8$ single crystals with different reduction time.** **a**, Temperature dependence of resistance of a $La_4Ni_3O_8$ single crystal obtained by reduction using 15 h with He as PTM. **b**, Temperature dependence of resistance of a $La_4Ni_3O_8$ single crystal obtained by reduction using 30 h with He as PTM. A pressure-driven crossover from metallic to semiconducting transport is observed.

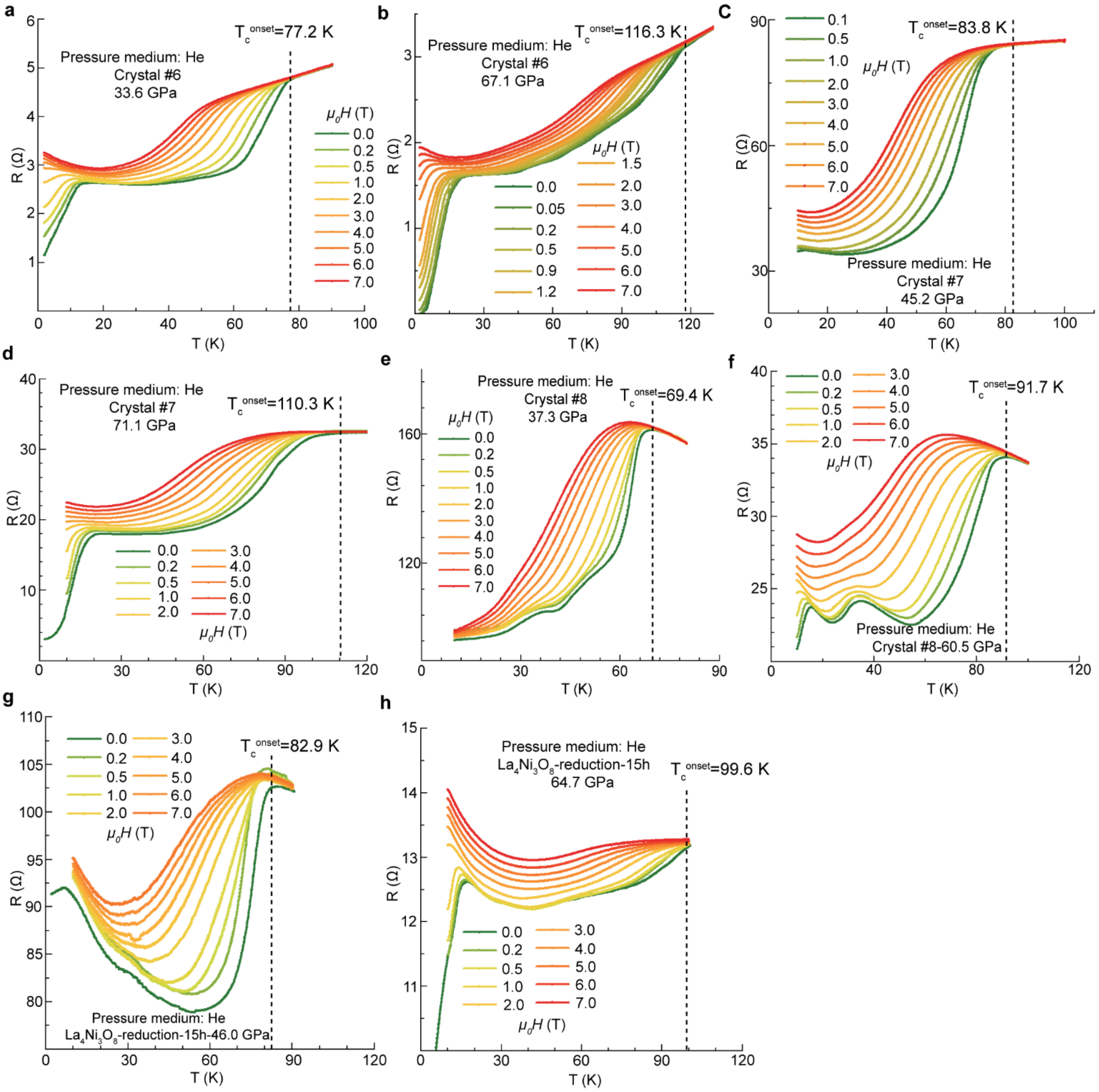

**Extended Data Fig. 4 | Magnetic-field-dependent resistance of $La_4Ni_3O_8$ crystals at high pressures.** Temperature-dependent resistance measured at selected fixed pressures for multiple $La_4Ni_3O_8$ crystals with applied magnetic fields. The numerical values on each trace denote magnetic field in Tesla (T). All measurements used helium as PTM. All crystals show suppression of transition as a function of magnetic field, consistent with a superconducting transition.

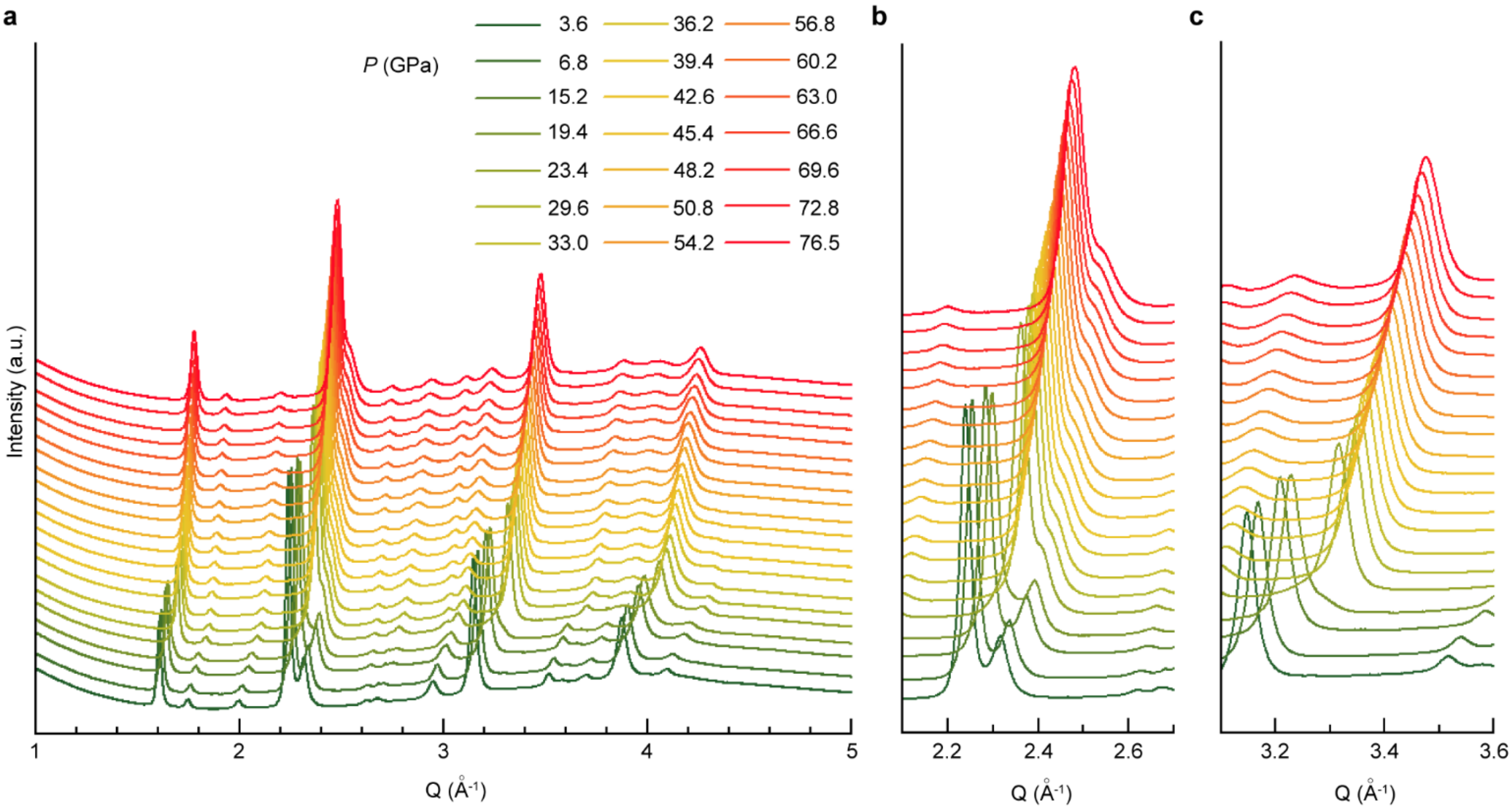

**Extended Data Fig. 5 | Synchrotron X-ray powder diffraction of pulverized $La_4Ni_3O_8$ single crystals under high pressure.** **a,** Room-temperature diffraction patterns collected at pressure up to 76.5 GPa (Run 1). **b-c,** Peak merging around $Q \sim 2.3$ and 3.3 $Å^{-1}$ in Run 1.